\documentclass[journal=jctcce,manuscript=article]{achemso}

\usepackage[version=3]{mhchem}
\usepackage{graphicx}
\usepackage{pdfpages}
\usepackage{flafter}
\usepackage{xcolor}
\usepackage{booktabs}
\usepackage{amsmath}
\usepackage{amssymb}
\SectionNumbersOn

\newcommand*\rscan{r$^2$SCAN}
\newcommand*\Fmm{\textit{Fm}$\bar{3}$\textit{m}}

\newcommand*\AgTwo{$A_{2g}$}
\newcommand*\Tog{$T_{1g}$}
\newcommand*\Ttg{$T_{2g}$}
\newcommand*\Ttu{$T_{2u}$}
\newcommand*\Aou{$A_{1u}$}

\author{Julia Santana-Andreo}
\email{julia.santana.andreo@uni-jena.de}
\affiliation[FSU Jena]
{Institute for Solid-State Theory and Optics, Friedrich-Schiller-Universit\"at
Jena, 07743 Jena, Germany}
\alsoaffiliation[Uni Oldenburg]
{Institute of Physics, Carl von Ossietzky Universit\"at Oldenburg, 26129
Oldenburg, Germany}
\author{Caterina Cocchi}
\email{caterina.cocchi@uni-jena.de}
\affiliation[FSU Jena]
{Institute for Solid-State Theory and Optics, Friedrich-Schiller-Universit\"at
Jena, 07743 Jena, Germany}
\alsoaffiliation[Uni Oldenburg]
{Institute of Physics, Carl von Ossietzky Universit\"at Oldenburg, 26129
Oldenburg, Germany}
\alsoaffiliation[Abbe Center]
{Abbe Center of Photonics, Friedrich-Schiller-Universit\"at Jena, 07745 Jena,
Germany}

\title{Origin of Negative Thermal Expansion in Metal-Organic Framework 5 beyond the Quasi-Harmonic Approximation}

\begin{document}

\begin{tocentry}
\includegraphics[width=3.25in]{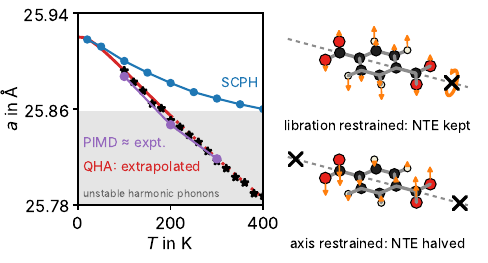}
\end{tocentry}
\AtEndDocument{\clearpage\includepdf[pages=-]{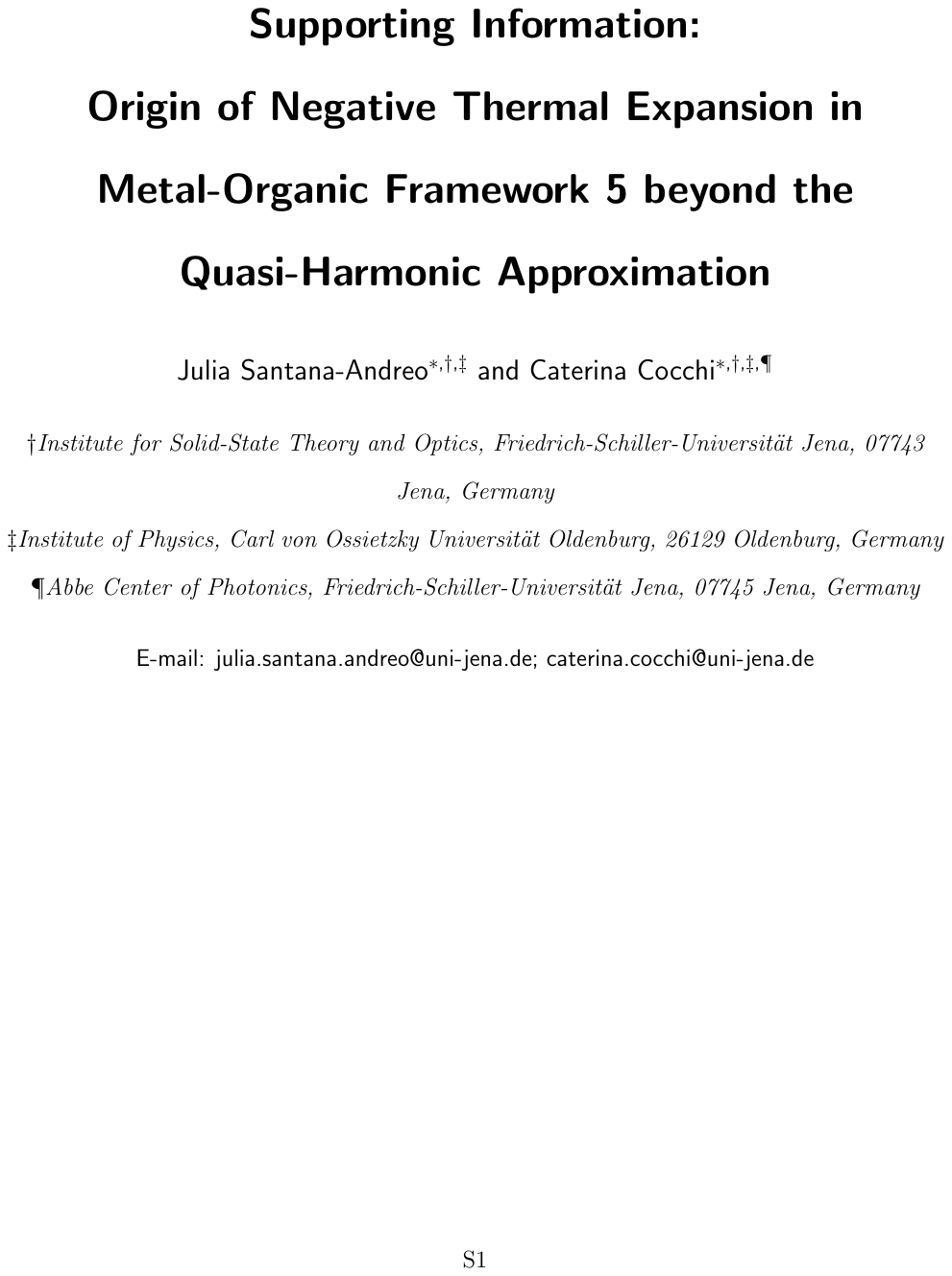}}

\begin{abstract}
Metal–organic frameworks (MOFs) display exceptionally large negative thermal expansion (NTE), commonly modeled in the quasi-harmonic approximation (QHA). However, even in small and well-established structures like MOF-5, the physical validity of the QHA remains unclear due to soft vibrational modes lying near dynamic instabilities. Using first-principles calculations and machine-learned potential simulations, we demonstrate that agreement between the QHA and experiment is a mathematical artifact of extrapolating into unphysical volume regimes with imaginary phonons. Employing molecular dynamics, we reveal that NTE is driven by transverse translations of the linker axis, with librations playing a negligible role. Furthermore, we show that standard self-consistent phonon methods underestimate contraction because Cartesian Gaussian fluctuations unphysically stiffen these transverse modes. We finally propose diagnostic criteria for QHA breakdown in flexible materials.
\end{abstract}

\newpage
\section{Introduction}

Negative thermal expansion (NTE) in open frameworks offers a compelling demonstration of how local vibrational dynamics dictate macroscopic thermodynamic behavior. In these architectures, volumetric contraction occurs when transverse motions of flexible bridging units exert an entropic pull on rigid inorganic nodes~\cite{barr+05jpcm, dove-fang16rpp}. Metal-organic
frameworks (MOFs) are especially relevant platforms for exploring this phenomenon, as their organic linkers support low-frequency vibrational modes~\cite{zhou-yild06prb} that drive exceptionally strong contraction~\cite{dubb+07acie}. As one of the most widely studied members of this material class,~\cite{li+99nat,butl+14jacs} MOF-5 has become the central benchmark for NTE in porous frameworks\cite{zhou+08prb, lock+10jpcc, lock+13dt}.
Several experiments have probed this effect without providing a compelling explanation for its origin. An early neutron scattering study attributed NTE to low-frequency modes in
which aromatic rings and nodes move as rigid units\cite{zhou+08prb}. A later experiment of the same kind concluded that the
transverse motion of the aromatic ring is the main contributor and that the lowest libration does not contribute\cite{lock+13dt}. Multi-temperature diffraction pointed to twisting, rotation, and libration of the linkers\cite{lock+10jpcc}. 

First-principles calculations have not settled the question either, disagreeing substantially on the magnitude of NTE in MOF-5 and its microscopic origin. Predictions with the
quasi-harmonic approximation (QHA), which is considered the standard method to investigate thermal expansion, differ by a factor of five depending on the underlying density
functional approach~\cite{wang+16mcp, zhou+08prb, ryde+19ats, elen+25npjcm}.
Various flavors of molecular dynamics (MD) simulations, including anharmonicity to all orders, deliver values closer to experiment~\cite{han-godd07jpcc, wies-zoje24npjcm, shar-sanv24npjcm,
lama+19jcp, qiu-ying26arxiv, zeng-mano26jcp}. Phonon
calculations ascribe NTE to a major contribution of a transverse acoustic mode at the zone boundary\cite{rimm+14pccp}, while unrestrained MD results relate
the contraction to linker motions~\cite{han-godd07jpcc, qiu-ying26arxiv}. A similar outcome was obtained for mesoporous frameworks through constrained dynamics of the isolated ligand~\cite{evan+19jmca}.

A central problem in solving this puzzle is that the modes responsible for NTE are poorly described by the QHA, which assumes every vibrational motion to be stable and harmonic at each volume. In MOF-5, the lowest rotational mode of the linkers is close to an instability\cite{ryde+19ats, sant+26es}: its
harmonic frequency vanishes under a small compression and is unusually
sensitive to the adopted numerical settings\cite{sant+26es, pall+22es}. This issue also affects other frameworks characterized by intense low-frequency modes and explored in high-throughput studies based on the QHA~\cite{nte-screening-26arxiv}. By replacing harmonic force constants with temperature-dependent effective ones, self-consistent phonon methods\cite{erre+14prb, tada-tsun15prb, erik+19ats} go beyond the QHA, including anharmonicity in the potential. Corresponding calculations can explain the NTE in inorganic crystals like \ce{ScF3}\cite{oba+19prm, yue+26arxiv}, but, to the best of our knowledge, they have not been applied to MOFs yet\cite{kapi+19jctc}.

To reconcile this picture and clarify whether the QHA can be trusted when NTE is driven by modes close to an instability and which linker motions carry the contraction, we combine the QHA, self-consistent phonons, as well as classical and path-integral MD on the same first-principles potential energy surface~\cite{erre+14prb, litm+24jcp}. We find that transverse linker translations carry the contraction, whereas agreement between QHA and experiments is a numerical artifact of extrapolating into unstable volume regimes. By comparing the results obtained for MOF-5 with \ce{ScF3}, where rigid rotations leave no extra coordinates to relax~\cite{oba+19prm}, we isolate the origin of this Cartesian stiffening in flexible frameworks and establish practical diagnostic criteria to validate quasi-harmonic predictions in high-throughput screenings.

\section{Computational Details}
\label{sec:comput}

\subsection{First-Principles Calculations}
All density-functional theory (DFT) calculations presented in this work are performed with the software \texttt{CP2K}\cite{kueh+20jcp} implementing the Gaussian and plane-wave formalism. We adopt Goedecker--Teter--Hutter pseudopotentials\cite{goed+96prb} and
MOLOPT basis sets of triple-$\zeta$ quality with two
polarization
functions\cite{vand-hutt07jcp}. Exchange and correlation are
treated with the \rscan{} meta-generalized-gradient
approximation\cite{furn+20jpcl} supplemented by the
D3 dispersion correction with
Becke--Johnson
damping\cite{grim+10jcp, grim+11jcc} (\rscan-D3), recently identified as the most suitable choice for the lattice dynamics of
MOF-5\cite{edza+25jctc}. The Brillouin zone of the
424-atom conventional cell, containing eight formula units, is sampled at the
$\Gamma$ point only. The plane-wave
cutoff of the real-space grid and the relative cutoff that assigns
Gaussian functions to their levels are set to 5200 and 800~Ry, respectively, for the equation of
state, and to 6500 and 800~Ry for forces and vibrational properties to properly converge soft modes\cite{sant+26es}.

Lattice parameters and atomic positions are optimized under \Fmm{}
symmetry, starting from structures adopted in previous
work\cite{edza+24jcp}. The static energy $E_\mathrm{static}(V)$, corresponding to the DFT
energy of the relaxed structure without vibrational contributions, is
computed at 17 volumes within
$\pm5\%$ of the relaxed volume and fitted to a third-order Birch--Murnaghan equation of state with minimum
$V_0$. 
Harmonic force constants are computed with
\texttt{Phonopy}\cite{togo23jpsj, togo23jpcm} by finite displacements of
0.01~\AA{} in the conventional cell. The energy along
soft modes is
obtained with \texttt{ModeMap}\cite{skel17modemap, skel+16prl} by
displacing the atoms along its
$\Gamma$-point eigenvector at fixed cell
parameters.

\subsection{Thermal Expansion}
The equilibrium volume $V(T)$ minimizes the Helmholtz free energy
\begin{equation}
  F(V,T) = E_\mathrm{static}(V) + F_\mathrm{vib}(V,T),
  \label{eq:qha}
\end{equation}
where $F_\mathrm{vib}$ is the free energy of harmonic phonons
summed over a $4\times4\times4$ mesh of wavevectors of the primitive
cell and evaluated at four volumes between 0 and $+2.5\%$ exhibiting real vibrational frequencies. The linear thermal-expansion
coefficient, $\alpha_\mathrm{lin} = (3V)^{-1}\,\partial V/\partial T$ is expressed in
the QHA as
\begin{equation}
  \alpha_\mathrm{lin} = \frac{1}{3B_TV}\sum_{\mathbf{q}j}
  \gamma_{\mathbf{q}j}\,c_{\mathbf{q}j}, \qquad
  \gamma_{\mathbf{q}j} = -\frac{\partial\ln\omega_{\mathbf{q}j}}
  {\partial\ln V},
  \label{eq:alpha}
\end{equation}
where $B_T$ is the isothermal bulk modulus, and $\omega_{\mathbf{q}j}$,
$c_{\mathbf{q}j}$, and $\gamma_{\mathbf{q}j}$ are the frequency, heat capacity, and Gr\"uneisen parameter of mode $j$ at wavevector
$\mathbf{q}$, respectively\cite{barr+05jpcm, dove-fang16rpp}. 

Self-consistent phonons (SCPH) replace the harmonic force constants by
effective ones, $\Phi_\mathrm{eff}(V,T)$, determined self-consistently
with quantum statistics in the 424-atom cell at nine temperatures
between 20 and 400~K\cite{erik+19ats, erre+14prb}. The required anharmonic forces
are given by a fourth-order force-constant potential fitted with
\texttt{hiPhive}\cite{erik+19ats} to \rscan-D3 forces of 74 structures
at $-1.3\%$ and used at six volumes between $-1.3$ and $+2.5\%$. The variational free
energy\cite{erre+14prb} becomes in this case
\begin{equation}
  F_\mathrm{SCH} = F_\mathrm{harm}[\Phi_\mathrm{eff}]
  + \big\langle V - \tfrac{1}{2}\,\mathbf{u}\cdot
    \Phi_\mathrm{eff}\,\mathbf{u} \big\rangle_{\Phi_\mathrm{eff}} ,
  \label{eq:fsch}
\end{equation}
where $\langle\cdot\rangle_{\Phi_\mathrm{eff}}$ is the average over the Gaussian
distribution of Cartesian displacements $\mathbf{u}$ defined by
$\Phi_\mathrm{eff}$ and including the leading cubic anharmonic correction~\cite{oba+19prm}. Hereafter, SCPH refers to this free energy
including third-order terms.

At each temperature, $F_\mathrm{vib}(V)$ is fitted with a polynomial of
first or second order in $V$, and $V(T)$ follows from the minimum of
Eq.~\eqref{eq:qha}. Besides $\alpha_\mathrm{lin}(T)$, we report the mean coefficient computed between 100 and 300~K,
$\bar\alpha_\mathrm{lin} = [V(300) - V(100)]/[3V(100)\,\Delta T]$, which
is less sensitive to numerical scatter and is the quantity compared with
experiment. To assess the role of the lowest libration of the linkers,
the QHA is evaluated with this mode treated as a one-dimensional
anharmonic oscillator.

\subsection{Machine-Learned Potentials and Molecular Dynamics}
To obtain a reference including anharmonicity to all orders, a Message-passing Atomic Cluster Expansion (MACE) potential\cite{bata+22nips} is fitted to \rscan-D3 energies and
forces computed for 253 MOF-5 structures, starting from
the MACE-MP-MOF0 model\cite{elen+25npjcm}, to reproduce DFT forces
to within 0.7\%. MACE-MP-MOF0 itself serves as a second, independent
potential, and MACE-MP-0 is used for \ce{ScF3}. These potentials directly deliver forces for SCPH calculations without a force-constant expansion.
The energy of each mode is computed both with the atoms displaced along its
eigenvector (rigid path) and with all other coordinates relaxed at each amplitude
(relaxed path).

Classical and path-integral MD at constant pressure and
temperature are run with \texttt{i-PI}\cite{litm+24jcp} in the 424-atom
unit cell, with two 100-ps runs at 100, 200, and 300~K, using 48,
24, and 16 beads at these temperatures to equally converge nuclear quantum
effects\cite{zeng-mano26jcp}.
MD simulations with restrained linker motions, including calculations for
\ce{ScF3}, are performed with the \texttt{ASE}\cite{lars+17jpcm} package using the barostat of Martyna, Tobias, and Klein\cite{mart+94jcp} with two to five runs
per case. Restrained and unrestrained calculations are compared after correcting
for the slow
equilibration of the transverse acoustic modes at the X
point of the Brillouin zone; see Supporting Information (SI) for further details.

\section{Results and Discussion}

\subsection{Structural Properties and Soft-Mode Characterization}
\label{sec:eos}

\begin{figure}[h!]
  \centering
  \includegraphics[width=\linewidth]{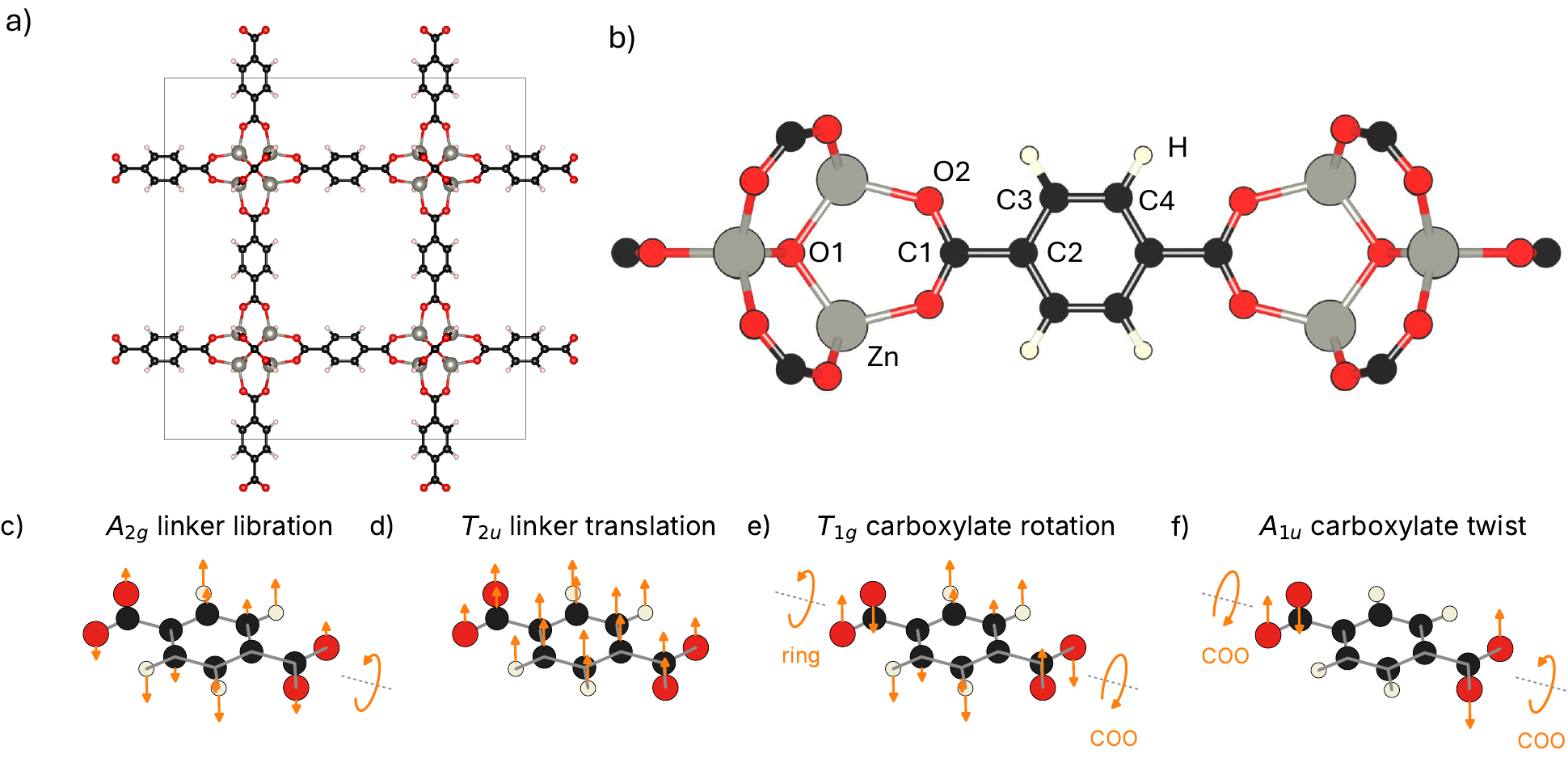}
  \caption{(a) Conventional cell of MOF-5 and (b) its
  building unit. Soft modes at $V_0$: (c) \AgTwo{} linker
  libration (1.0~meV), (d) \Ttu{} translation
  perpendicular to the ring (2.5~meV), (e) carboxylate \Tog{}
  rotation (10.0~meV), and (f) \Aou{} carboxylate group twist
  (5.7~meV), with the straight arrows visualizing the harmonic eigenvector on the linker atoms (nodes omitted) and the curled ones showing rotation direction
  about the linker axis (dotted segment).}
  \label{fig:structure}
\end{figure}

MOF-5 consists of a cubic framework of \ce{Zn4O} nodes connected by BDC linkers (Figure~\ref{fig:structure}a,b)\cite{li+99nat}, with static
lattice parameter $a_0 = 25.858$~\AA{} and bulk modulus $B_0 = 17.42$~GPa, in line with earlier \textit{ab initio} predictions~\cite{edza+25jctc, ryde+19ats}. The
soft modes responsible for the NTE belong to two families of
linker motions.
In the first, linkers move as rigid bodies, librating about their linker axis (\AgTwo{} at 1~meV and \Tog{} at 2.5~meV) and translating perpendicularly to it (\Ttu{} and a second
triplet just above the \Tog{} libration; Figure~\ref{fig:structure}c-e).
The second family includes a torsion (\Tog{} at 10~meV and \Ttg{}) of the carboxylate groups C1 and O2 in Figure~\ref{fig:structure}b). Here, the rotation is against the ring and opens a dihedral angle (Figure~\ref{fig:structure}e), thereby breaking coplanarity and $\pi$-conjugation: this explains the ten times larger frequency compared to the \AgTwo{} mode. Another member of this
family, the \Aou{} mode (5.7~meV), rotates the two carboxylate groups
of each linker in opposite directions, leaving the ring at
rest (Figure~\ref{fig:structure}f).
Both families of modes have been observed in MOF-5 by inelastic neutron
scattering~\cite{zhou-yild06prb, zhou+08prb}, multi-temperature
diffraction\cite{lock+10jpcc, lock+13dt}, and $^2$H solid-state
nuclear magnetic resonance\cite{goul+08jacs}. It is worth noting that the convergence of these modes, particularly of \AgTwo{} (1~meV), lies close to the limit of our numerical resolution; their dependence on the exchange-correlation functional are
documented in the SI (Sections~S1 and S3).

\subsection{The Quasi-Harmonic Approximation}
\label{sec:nte}

\begin{figure}[h!]
  \centering
  \includegraphics[width=\linewidth]{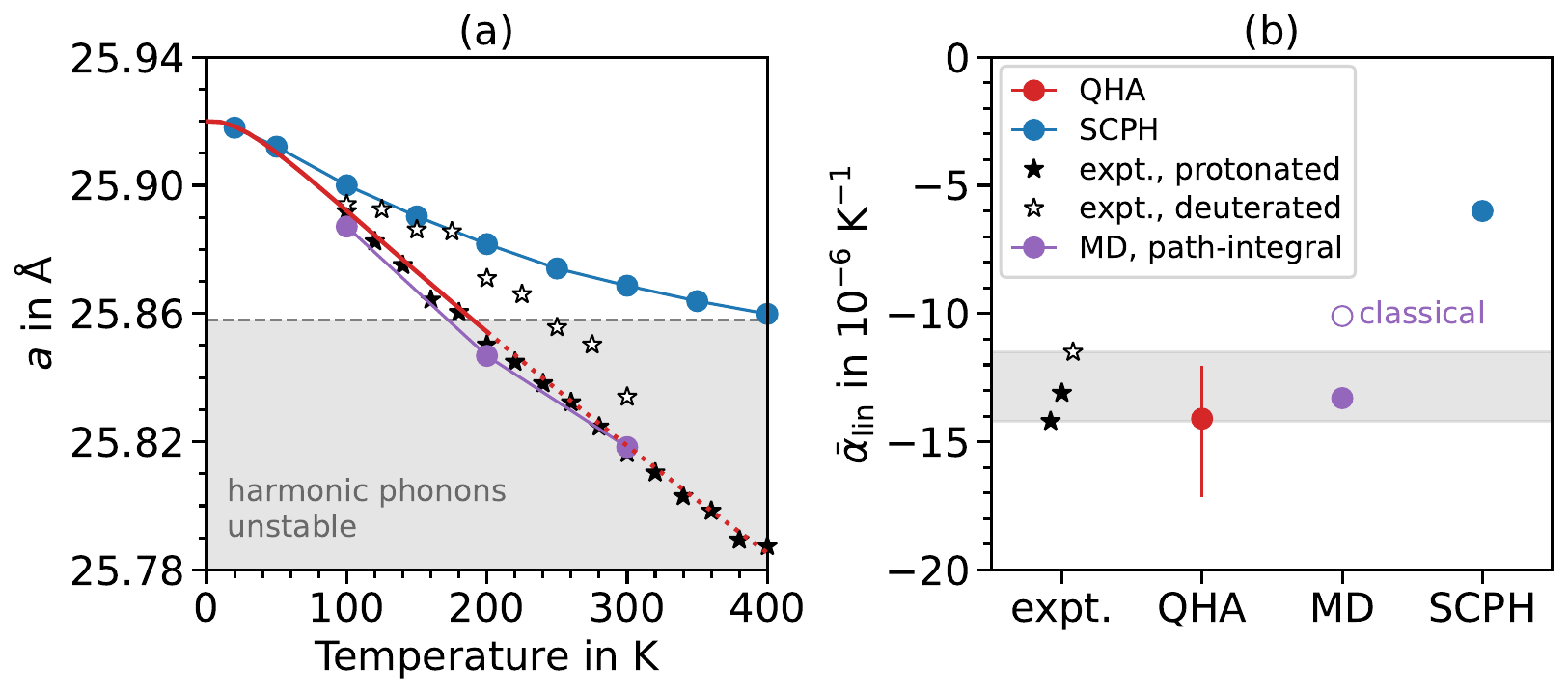}
  \caption{Thermal expansion of MOF-5. (a) Lattice parameter (dashed:
  static value; gray: volumes at which the harmonic phonons are
  unstable; QHA dotted where $V(T)$ lies below the smallest
  stable volume). Experiment: single-crystal diffraction of
  protonated\cite{lock+10jpcc} (filled) and
  deuterated\cite{lock+13dt} (open) samples. (b) Mean coefficient
  $\bar\alpha_\mathrm{lin}$ computed between 100 and 300~K. The bar associated with the QHA indicates linear fits
  with different sets of volumes. MD: classical
  (open circle) and path-integral (filled); experiment: linear fits of the
  lattice parameters in (a) and the value reported from powder
  diffraction ($-13.1\times10^{-6}$~K$^{-1}$)\cite{lock+10jpcc}.}
  \label{fig:nte}
\end{figure}

In the QHA, zero-point motion expands the volume by 0.72\% with respect to the equilibrium reference $V_0$, with the volume further decreasing upon heating from the lowest temperatures (Figure~\ref{fig:nte}a). The resulting $\alpha_\mathrm{lin}$ stays between $-12.6\times10^{-6}$~K$^{-1}$ and $-14.7\times10^{-6}$~K$^{-1}$ from 50 to 400~K, in agreement with experiments\cite{zhou+08prb, lock+10jpcc, lock+13dt}. However, because negative thermal expansion inherently drives the crystal into smaller volumes upon heating ($V < V_0$), the physical validity of the QHA hinges on the stability of the phonon spectrum under compression. Upon compression, the \AgTwo{} libration and a broad manifold of librational branches soften rapidly, with the first imaginary frequencies emerging at $-0.7\%$ strain. Earlier calculations\cite{ryde+19ats} indicate that the instability along \AgTwo{} corresponds to a shallow double well toward the \textit{Fm}$\bar{3}$ phase. Its energy barrier lies below the thermal energy above $\sim$40~K, ensuring that the time-averaged structure remains cubic across all temperatures, as observed experimentally\cite{lock+10jpcc}.

This mode-softening reveals a fundamental limitation of the QHA. Volumes containing imaginary frequencies and therefore lacking harmonic free energy must be discarded, as they produce an unphysical step in $F_\mathrm{vib}(V)$\cite{kama-pers26arxiv}. For the \AgTwo{} branch, this artificial jump amounts to $28$~meV/f.u.\ at 300~K between $V_0$ and $-0.7\% \, V_0$, a value comparable to the entire vibrational contribution to the equation of state over this interval. Treating the \AgTwo{} branch as a one-dimensional anharmonic oscillator shows that its true free-energy variation across this range is only $-1.1$~meV/f.u., demonstrating how severely the harmonic approximation distorts the thermodynamic landscape near soft-mode instabilities.

Restricting the QHA exclusively to dynamically stable volumes ($V \ge V_0$) does not resolve the problem either. Above $\sim$200~K, the predicted QHA volume contracts below the smallest dynamically stable volume (gray area in Figure~\ref{fig:nte}a). Hence, room-temperature predictions $V(T)$ are mere extrapolations of $F_\mathrm{vib}(V)$ that depend critically on the sampled volumes and fitting function. A linear fit leaving out one of the four stable volumes or incorporating $-0.7\%$ strain shifts the mean coefficient between 100 and 300~K from $-14.1\times10^{-6}$~K$^{-1}$ to between $-12.1$ and $-17.1\times10^{-6}$~K$^{-1}$ (Figure~\ref{fig:nte}b), while a quadratic fit widens this range between $-9.8$ and $-29.8\times10^{-6}$~K$^{-1}$. The apparent agreement between QHA predictions and room-temperature experiments is coincidental, resting either on extrapolating free energies beyond dynamically stable volumes or on introducing artifacts by discarding imaginary frequencies (Section~S4).

\subsection{Anharmonic Treatments}
\label{sec:scph}

Self-consistent phonons stabilize the soft modes at every volume and temperature. At $-1.3\%$ compression, the
harmonic spectrum of the conventional cell has ten imaginary modes (Section~S5.2).
With the effective force constants,
\AgTwo{} becomes real at 20~K
(5.9~meV), owing to the zero-point motion of the modes coupled to it,
and rises to 13.3~meV at 300~K. The \Aou{} mode rises from 3.1~meV in the harmonic
approximation to 14.3~meV at 300~K.

\begin{figure}[tbp]
  \centering
  \includegraphics[width=\linewidth]{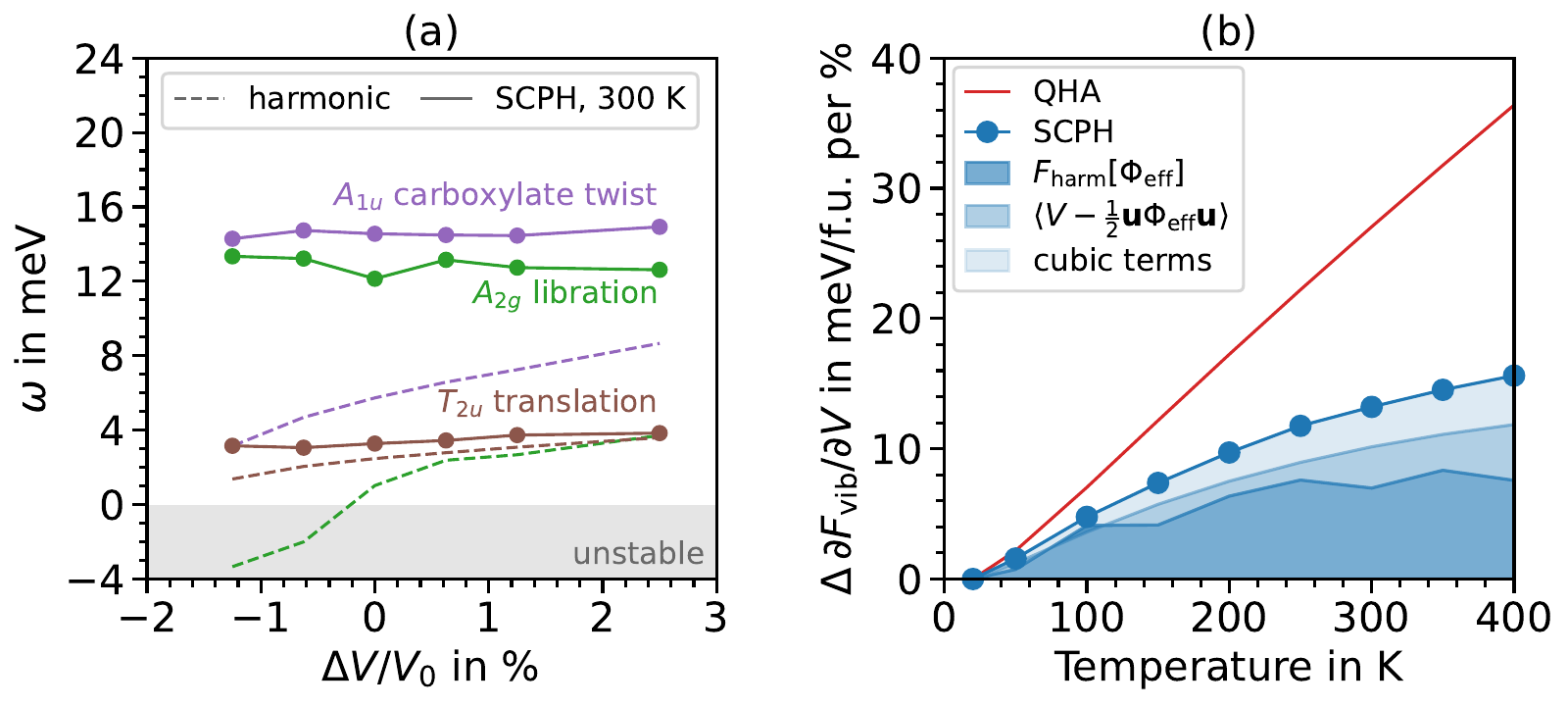}
\caption{Anharmonic renormalization of lattice vibrations and free-energy derivatives in MOF-5. 
(a) $\Gamma$-point frequencies of the soft modes as a function of volume strain, comparing harmonic predictions (dashed; imaginary frequencies as negative values) with 300~K SCPH results (solid/symbols). 
(b) Temperature evolution relative to 20~K of $\Delta(\partial F_\mathrm{vib}/\partial V)$ for QHA (red) and SCPH (black). Stacked shading decomposes the total SCPH derivative into $F_\mathrm{harm}[\Phi_\mathrm{eff}]$, anharmonic expectation value, and cubic corrections.}
\label{fig:renorm}
\end{figure}

The renormalization additionally renders librations nearly independent of
volume, so that their Gr\"uneisen parameters, which are large and negative in the
harmonic approximation, almost vanish
(Figure~\ref{fig:renorm}a). At 300~K, the frequencies of the \AgTwo{} and \Aou{} mode stay within
about 1~meV of their mean between $-1.3$ and $+2.5\%$ of $V_0$, whereas the
harmonic \AgTwo{} frequency goes from imaginary to real over this range. The lowest \Ttu{} translation behaves oppositely: it
still hardens on expansion, from 3.2 to 3.7~meV, and keeps a Gr\"uneisen
parameter of about $-7$. 

The SCPH free energy can be evaluated at all volumes, and the resulting $V(T)$ requires no extrapolation: it stays within $+0.7\%$ of $V_0$ up to 400~K, well inside the six volumes of the calculation. The zero-point expansion is nearly the same as in the QHA, 0.70\% against 0.72\%. The NTE, however, is weaker: $\bar\alpha_\mathrm{lin} = (-6.0\pm0.2)\times10^{-6}$~K$^{-1}$ between 100 and 300~K, with an uncertainty determined by the force-constant potential fit rather than by the Brillouin zone sampling.

The origin of this reduced contraction lies in a competition between opposing anharmonic contributions to the free energy (Figure~\ref{fig:renorm}b). On the one hand, quartic terms harden the soft librational modes under compression, raising the free energy and opposing volumetric contraction. As a result, the volume derivative of the effective harmonic free energy, $F_\mathrm{harm}[\Phi_\mathrm{eff}]$, grows to only a quarter of its corresponding QHA value. On the other hand, the remaining two terms of the free energy partially restore the contraction: both the anharmonic expectation value in Eq.~\eqref{eq:fsch} and the cubic terms lower the free energy more effectively on the compressed side. Without the cubic corrections, $\bar\alpha_\mathrm{lin}$ would drop further to $-4.7\times10^{-6}$~K$^{-1}$. Ultimately, because quartic hardening dominates, the net volume derivative of the SCPH free energy grows only half as much as in the QHA, explaining why SCPH underestimates macroscopic contraction. A similar competition between quartic suppression and cubic restoration of NTE was previously observed in \ce{ScF3}\cite{oba+19prm}.

This reduced free-energy slope has a direct structural consequence when comparing SCPH lattice parameters against experiment (Figure~\ref{fig:nte}a). At 100~K, the calculated SCPH lattice parameter agrees exceptionally well with single-crystal diffraction data (within 0.03\%)\cite{lock+10jpcc, lock+13dt}. Between 100 and 300~K, however, $a(T)$ contracts only about half as much as in the experimental datasets, yielding $\bar\alpha_\mathrm{lin} = (-6.0\pm0.2)\times10^{-6}$~K$^{-1}$ compared to $-14.2\times10^{-6}$~K$^{-1}$ (protonated\cite{lock+10jpcc}) and $-11.5\times10^{-6}$~K$^{-1}$ (deuterated\cite{lock+13dt}; Figure~\ref{fig:nte}b). Above $\sim$190~K (protonated) and $\sim$250~K (deuterated), measured lattice parameters contract below the calculated static value $a_0$, driving the physical crystal directly into the volume regime where harmonic phonons are dynamically unstable.

Molecular dynamics simulations including the anharmonicity to all orders seamlessly capture this thermal contraction on the same potential energy surface (Figure~\ref{fig:nte}a). Evaluated with a machine-learned potential fitted to \rscan{}, which reproduces the QHA to within $1\times10^{-6}$~K$^{-1}$ (Table~\ref{tab:alpha}),  path-integral MD reproduces the measured lattice parameter of the protonated crystal to within 0.005~\AA{}  at 100, 200, and 300~K (Figure~\ref{fig:nte}a). The resulting mean expansion coefficient,$\bar\alpha_\mathrm{lin} = (-13.3\pm0.3)\times10^{-6}$~K$^{-1}$, lies between the value reported from powder diffraction\cite{lock+10jpcc} and single-crystal measurements (Figure~\ref{fig:nte}b), in agreement with recent predictions~\cite{zeng-mano26jcp}. Comparing path-integral MD with classical simulations ( $\bar\alpha_\mathrm{lin} =(-10.1\pm0.3)\times10^{-6}$~K$^{-1}$) demonstrates that nuclear quantum effects account for about one quarter of the total NTE contribution, $(-3.2\pm0.4)\times10^{-6}$~K$^{-1}$ (Table~\ref{tab:alpha}). 

Evaluating all three theoretical approaches on this unified potential energy surface allows a direct, unambiguous comparison of their approximations (Table~\ref{tab:alpha}). With quantum statistics, SCPH without the cubic terms gives $-4.3\times10^{-6}$~K$^{-1}$ on the fitted potential in agreement with $-4.7\times10^{-6}$~K$^{-1}$ computed from \rscan-D3 forces. With classical statistics, SCPH recovers less than a tenth of the contraction predicted by classical MD when cubic terms are omitted, and only a fifth when cubic corrections are included. Since both methods sample the same potential energy surface, this deficit establishes that the failure of SCPH to capture full contraction is an intrinsic limitation of the Cartesian Gaussian approximation, rather than an artifact of the underlying exchange-correlation functional (further details in Sections~S4--S6).

The QHA results coincide with MD predictions for both classical and quantum statistics when $F_\mathrm{vib}(V)$ is fitted linearly over all stable volumes, using either \rscan-D3 or the fitted machine-learned potential (Table~\ref{tab:alpha}). This agreement, however, is highly coincidental and sensitive to the selected volume window. On a dense volume series evaluated with the machine-learned potential, the harmonic free energy does not possess any actual equilibrium volume above $\sim$65~K, and linear fits across different four-volume windows yield coefficients ranging between $-18.5$ and $-9.4\times10^{-6}$~K$^{-1}$ (Table~S9). Ultimately, full anharmonicity in MD neither suppresses NTE, as self-consistent phonons do through Cartesian mode-stiffening, nor enhances it, as previously hypothesized\cite{wang+16mcp}; instead, it captures the true physical contraction without relying on unphysical volume extrapolations.

\begin{table}[htbp]
  \caption{Mean coefficient $\bar\alpha_\mathrm{lin}$ of MOF-5 between
  100 and 300~K ($10^{-6}$~K$^{-1}$) with quantum and classical
  statistics. QHA: linear fit over the stable volumes; MD: path-integral
  and classical MD.}
  \label{tab:alpha}
  \begin{tabular}{lcccc}
    \toprule
    & \multicolumn{2}{c}{\rscan-D3} & \multicolumn{2}{c}{fitted potential} \\
    & quantum & classical & quantum & classical \\
    \midrule
    QHA & $-14.1$ & $-10.6$ & $-13.2$ & $-9.8$ \\
    SCPH without cubic terms & $-4.7$ & -- & $-4.3$ & $-0.7$ \\
    SCPH & $-6.0\pm0.2$ & -- & -- & $-2.3$ \\
    MD & -- & -- & $-13.3\pm0.3$ & $-10.1\pm0.3$ \\
    \midrule
    experiment & \multicolumn{4}{c}{$-14.2$ (protonated\cite{lock+10jpcc}),
      $-11.5$ (deuterated\cite{lock+13dt})} \\
    \bottomrule
  \end{tabular}
\end{table}

\subsection{Origin of the Contraction}
\label{sec:motions}

\begin{figure}[htbp]
  \centering
  \includegraphics[width=\linewidth]{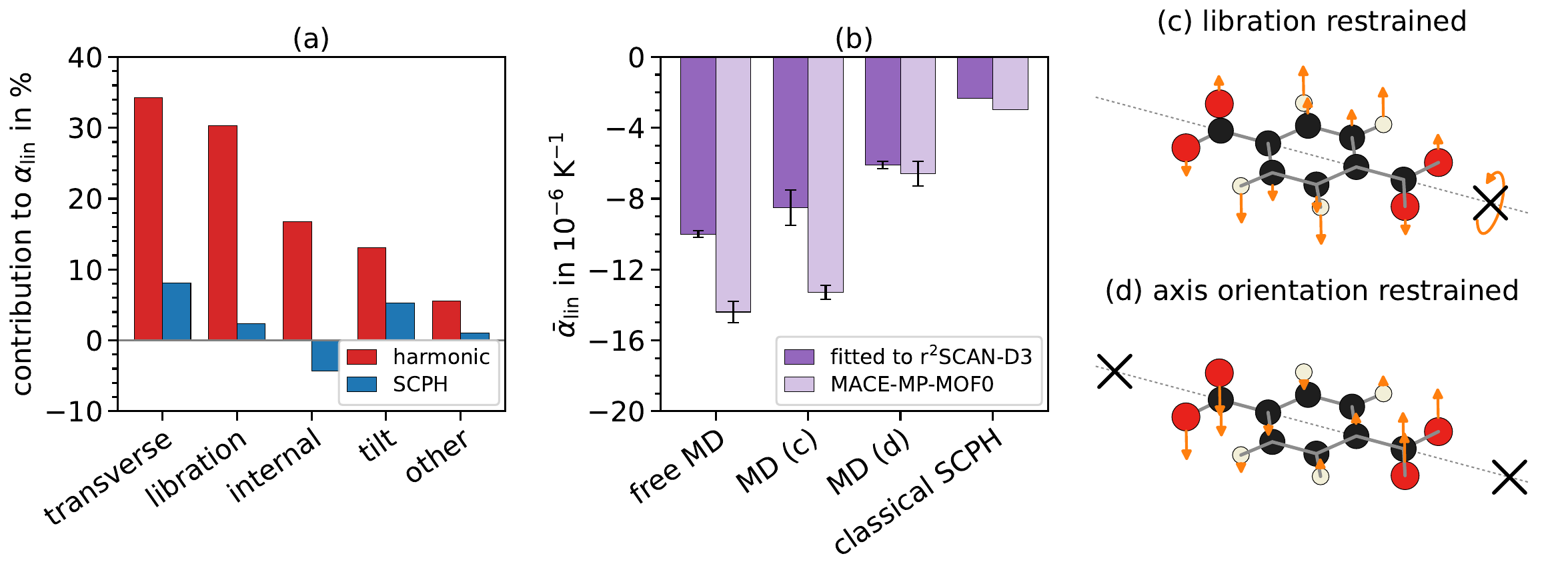}
  \caption{Microscopic origin of NTE in MOF-5. (a)
  Contribution of each linker motion to $\alpha_\mathrm{lin}$ at
  300~K in the harmonic approximation in the SCPH. (b)  Mean linear thermal expansion coefficient $\bar\alpha_\mathrm{lin}$ computed between 100
  and 300~K.
  (c) Restrained libration about the linker axis, held at its
  self-consistent frequency, and (d) restrained orientation of the linker axis, defined
  by the two carboxylate C atoms, indicated by the arrows.
  }
  \label{fig:character}
\end{figure}

To identify which ligand motion drives volume contraction, we project each
mode onto rigid-body linker and node degrees of freedom, weighting it by its contribution
to $\alpha_\mathrm{lin}$ according to Eq.~\eqref{eq:alpha}. In the harmonic approximation, volumetric contraction is dominated by modes below 10~meV, and is shared mainly by two rigid-body motions of the linkers with large negative Gr\"uneisen parameters: transverse translations perpendicular to
the linker axis and librations about it (Figure~\ref{fig:character}a). Secondary contributions arise from internal motions,
mainly carboxylate group torsion against the aromatic ring, followed by linker tilts. Under self-consistent phonon renormalization at 300~K, however, the volume sensitivity of all modes is strongly suppressed. Librations undergo the most dramatic reduction: their Gr\"uneisen parameter falls from $-32$ to $-1.3$, reducing their contribution to thermal expansion by over an
order of magnitude and leaving residual contraction to be carried almost entirely by transverse translations and tilts. This pronounced discrepancy between harmonic and self-consistent projections—specifically regarding whether linker librations are active or dormant—demonstrates the limitations of mode-projection analysis and motivates a direct, non-perturbative test using restrained molecular dynamics.

To solve this conflict, we perform MD simulations with selective harmonic  restraints on individual linker motions and compute the residual thermal expansion
(Figure~\ref{fig:character}b). Using both machine-learned potentials, NTE persists when
the libration is held at its self-consistent frequency
(Figure~\ref{fig:character}c). In contrast, restraining the orientation of the
linker axis (Figure~\ref{fig:character}d), which stiffens both its tilts and
the transverse modes, removes 39--54\% of the total contraction. Specifically, with MACE-MP-MOF0, $\bar\alpha_\mathrm{lin}$ shifts only slightly from
$(-14.4\pm0.6)\times10^{-6}$~K$^{-1}$ in free dynamics to $(-13.3\pm0.4)\times10^{-6}$~K$^{-1}$ under libration
restraint, but drops sharply to $(-6.6\pm0.7)\times10^{-6}$~K$^{-1}$ when the linker axis is restrained. An identical trend is obtained with the potential fitted to \rscan-D3 (Table~S9). Both 
free and libration-restrained values are corrected for the incomplete
thermalization of the transverse acoustic modes at X. 

Contraction is therefore mostly determined by linker motions, in agreement with inelastic neutron scattering and
diffraction measurements~\cite{lock+13dt}: transverse motion (the so-called ``trampoline mode'') drives the contraction, while the
lowest libration remains inactive. The transverse acoustic modes at X, to which
Rimmer et al.\ assigned a major contribution from harmonic
phonons\cite{rimm+14pccp}, account for about a quarter of the classical
NTE in MD simulations, consistent with their major
role beyond the harmonic approximation.
SCPH, by contrast, retains only about a fifth of the
contraction with the same potentials and classical
statistics (Figure~\ref{fig:character}b). Its description of the libration is not
the cause: SCPH places the libration of the
linkers about three times higher than MD with the same
potential, but the restrained dynamics shows that a stiff
libration keeps the NTE. Stiffening the transverse modes
removes it, and SCPH does stiffen them: at
300~K, the transverse coordinate of the linker lies 54\% above its
harmonic frequency, against 6\% in MD (MACE-MP-MOF0). 

The intrinsic anharmonicity of the transverse modes accounts for very little of this stiffening; instead, it is driven predominantly by coupling to rotational linker motions. In the self-consistent phonon solutions at 100 and 300~K, fluctuations of the librations, carboxylate group torsions, and tilts account for 62--78\% of the frequency shift of the transverse acoustic modes at X\cite{oba+19prm}. SCPH thus suppresses macroscopic contraction not through the stiffness of the librations themselves, but through the artificial mode-hardening that rotational fluctuations impose on the transverse modes responsible for the contraction.

SCPH represents the nuclear fluctuations as
a Gaussian in Cartesian displacements, which describes the rotational
motions of the linker poorly. Cartesian treatments hybridize
roto-librations with high-energy vibrations and stiffen them
unphysically\cite{sici+24prb}. Along the \AgTwo{} libration, the Gaussian samples
displacements along straight lines. At the amplitudes reached in molecular
dynamics at 300~K, such a displacement costs
three to five times more energy than the same amplitude with all other coordinates
relaxed, and an order of magnitude more at larger amplitudes. This holds with
\rscan{} as with the potentials. Along the lowest \Ttu{}
translation, the two paths nearly coincide.

\ce{ScF3} provides a valuable counterexample (further details in Sections~S5 and S6). Its octahedra rotation leaves no
other free coordinate at fixed cell, and the two paths agree to within 3\%.
SCPH recovers 81\% of the classical NTE of
MD with the cubic terms, against 21--23\% in MOF-5. We therefore propose that the Cartesian Gaussian, which
moves the atoms of a rotating linker along straight lines instead of
arcs, samples configurations of high energy and, through the coupling,
stiffens the transverse modes that carry the contraction. 

\section{Conclusions}

In this study, we resolved two long-standing questions regarding the negative thermal expansion of MOF-5: first, whether agreement between the quasi-harmonic approximation and experiment is physically meaningful when soft modes lie near lattice instabilities, and second, which microscopic linker motions actually carry the macroscopic contraction.
Our results demonstrate that agreement between the QHA and experimental NTE cannot be taken as evidence that the approximation holds. In MOF-5, the QHA reproduces measured expansion only through mathematical extrapolation: above 200~K, the predicted volume falls outside the regime where harmonic phonons remain dynamically stable, rendering the computed thermal expansion coefficient highly sensitive to the choice of fitted volumes. In contrast, path-integral MD evaluated on a machine-learned potential fitted to $\text{r}^2\text{SCAN-D3}$ naturally reproduces experimental contraction across the entire temperature range without extrapolation, establishing that nuclear quantum effects contribute approximately one-quarter of the total NTE. 

Using restrained molecular dynamics, we directly established the microscopic origin of the contraction: macroscopic NTE is driven by transverse translations of the linker axis, whereas linker librations play a negligible role. Restraining the libration leaves thermal expansion virtually unchanged, whereas restraining the orientation of the linker axis eliminates up to half of the contraction.
This mechanism also explains why SCPH recovers less than half of the measured contraction. SCPH unphysically stiffens transverse acoustic modes through artificial coupling to rotational fluctuations. Since standard SCPH represents nuclear fluctuations as Gaussians in Cartesian coordinates, it forces atomic displacements along straight lines rather than rotational arcs, sampling high-energy configurations. In contrast, for $\text{ScF}_3$, where rigid octahedral rotations leave no unconstrained coordinates to relax, the same Cartesian approximation successfully recovers most of the contraction.

These findings carry direct implications for high-throughput computational screenings that select flexible frameworks based on intense low-frequency modes~\cite{nte-screening-26arxiv}. To prevent spurious QHA predictions, we propose two practical diagnostic checks: (i) verifying whether the predicted $V(T)$ trajectory remains entirely within the volume range where all mesh frequencies are real, and (ii) testing the sensitivity of the expansion coefficient to the fitted volume window. Where soft modes involve rotations of molecular units, Cartesian self-consistent phonons must likewise be validated against molecular dynamics.
Looking forward, self-consistent phonon formalisms formulated in curvilinear coordinates offer a promising route toward computationally efficient, fully reliable free-energy methods for flexible molecular frameworks. Meanwhile, machine-learned potentials trained on first-principles data make path-integral MD an accessible benchmark for large-cell framework materials, while restrained dynamics provides a clean, causal protocol for dissecting thermodynamic contributions mode by mode.

\section*{Data and Software Availability}
The data underlying this study are available in the article, the
Supporting Information, and on Zenodo (DOI: 10.5281/zenodo.24137253).
The scripts used to generate and analyze the results are available in
the same repository.

\begin{suppinfo}
The Supporting Information is available free of charge. It contains
the numerical setup and soft modes, the fitted potential, the hybrid
functional, details of the QHA and SCPH, the calculations with
machine-learned potentials, and the computational cost.
\end{suppinfo}

\begin{acknowledgement}
J.S.A. acknowledges funding from the Evonik Stiftung. The computational resources were
provided by the North-German Supercomputing Alliance (NHR), project
nic00084. Claude (Anthropic) was used to assist with data analysis
scripts and with editing the manuscript; the authors reviewed all
content and take full responsibility for it.
\end{acknowledgement}

\bibliography{references}

\end{document}